\documentclass[aps,prd,reprint,longbibliography,floatfix,nofootinbib,superscriptaddress]{revtex4-2}
\usepackage{amsmath,amssymb,bm,graphicx,xcolor}
\usepackage{microtype}
\usepackage[unicode,hidelinks]{hyperref}
\newcommand{\Tr}{\operatorname{Tr}}

\newcommand{\D}{\mathcal D}
\newcommand{\ens}[2]{\ensuremath{\mathrm{#1}_{\mathrm{#2}}}}
\makeatletter
\newenvironment{inlinetable}
 {\par\addvspace{\intextsep}\noindent\begin{minipage}{\columnwidth}\def\@captype{table}}
 {\end{minipage}\par\addvspace{\intextsep}}
\newenvironment{inlinefigure}
 {\par\addvspace{\intextsep}\noindent\begin{minipage}{\textwidth}\def\@captype{figure}}
 {\end{minipage}\par\addvspace{\intextsep}}
\newlength{\journalcolumn}
\newenvironment{columnfigure}
 {\noindent\begin{minipage}[t]{\journalcolumn}\vspace{0pt}\def\@captype{figure}}
 {\end{minipage}}
\makeatother
\begin{document}
\title
{Digitizing \texorpdfstring{$SU(N)$}{SU(N)} lattice gauge fields for quantum simulation}

\author{Zi-Qi Huang}
\affiliation{School of Science and Engineering, The Chinese University of Hong Kong (Shenzhen), Longgang, Shenzhen, Guangdong, 518172, P.R. China}

\author{Yao Ji}
\email{Corresponding author: yaoji@cuhk.edu.cn}
\affiliation{School of Science and Engineering, The Chinese University of Hong Kong (Shenzhen), Longgang, Shenzhen, Guangdong, 518172, P.R. China}
\affiliation{South China Center for Particle and Nuclear Physics, Southern Center for Nuclear-Science Theory (SCNT), Institute of Modern Physics, Chinese Academy of Sciences, Huizhou 516000, China}

\author{Ru-Qi Sun}
\affiliation{School of Science and Engineering, The Chinese University of Hong Kong (Shenzhen), Longgang, Shenzhen, Guangdong, 518172, P.R. China}

\author{Zhen Wang}
\affiliation{School of Science and Engineering, The Chinese University of Hong Kong (Shenzhen), Longgang, Shenzhen, Guangdong, 518172, P.R. China}

\author{Dian-Jun Zhao}
\email{Corresponding author: zhaodianjun@cuhk.edu.cn}
\affiliation{School of Science and Engineering, The Chinese University of Hong Kong (Shenzhen), Longgang, Shenzhen, Guangdong, 518172, P.R. China}

\author{Jian-Hui Zhang}
\email{Corresponding author: zhangjianhui@cuhk.edu.cn}
\affiliation{School of Science and Engineering, The Chinese University of Hong Kong (Shenzhen), Longgang, Shenzhen, Guangdong, 518172, P.R. China}
\affiliation{South China Center for Particle and Nuclear Physics, Southern Center for Nuclear-Science Theory (SCNT), Institute of Modern Physics, Chinese Academy of Sciences, Huizhou 516000, China}

\begin{abstract}
%
We propose a general framework for discretizing the $SU(N)$ gauge group in lattice simulations in which each link takes values in a finite set of matrices.
In a digital quantum simulation, each allowed link value could be mapped to a distinct basis state of a qubit register.
A suitably chosen left coset, together with the inverses of its elements, extends the link set into regions of the gauge group that the original finite subgroup construction samples sparsely.
We determine the $SU(N)$ elements in the finite set by fitting the lattice outcome from the discrete set to continuous group prediction using two small-loop observables.
The resulting discrete link values can mitigate the undesirable freeze-out behavior. For larger Wilson loops, the discrepancy between results obtained using the continuous and discrete set decreases systematically as the finite set is enlarged, thereby overcoming the size constraint in the crystal subgroup approach.  
\end{abstract}

\maketitle
\setlength{\journalcolumn}{\columnwidth}

\section{Introduction}

In quantum chromodynamics (QCD), the oscillatory weight of the real-time path integral obstructs the standard Monte Carlo sampling. 
A quantum computer could in principle simulate real-time dynamics by applying the time-evolution operator directly to a quantum state~\cite{Bauer:2022hpo}.
However, to facilitate lattice QCD simulations on a quantum computer, several major challenges must be overcome, including the development of a general procedure for encoding the gluon field in a finite register. 
Even on a finite lattice space, the gauge field on each link can take any value in $SU(3)$ in current state-of-the-art lattice QCD simulations, thanks to the enormous computing power and storage capacity of modern supercomputers.
This is, however, far from the case for current and near-future quantum devices. The limited qubit counts and circuit depths 
thus motivate systematic digitization schemes that reduce the complexity of lattice QCD simulations while still maintaining reasonable predictive power for real-world QCD observables. 

One approach is to reduce the degrees of freedom on each gauge link so that no real-time matrix multiplication is required during the quantum simulation. This corresponds to constructing a finite subset/subgroup of the original gauge group, supplemented with a ``multiplication table'' so that all matrix multiplication operations can be performed equivalently using a ``lookup table''. 
This is commonly known as the group digitization, where each link is allowed to take only $K$ different matrix values. 
A register of $\lceil\log_2 K\rceil$ qubits then suffices to label all the allowed elements in the finite set.
For instance, seven qubits can accommodate the 120 elements of the binary icosahedral subgroup of $SU(2)$.

Other formulations offer different ways to select a finite set of states, thereby reducing the cost for quantum resources.
Using the chromo-electric basis in lattice simulations, one retains a finite number of irreducible representations of the underlying gauge group~\cite{Byrnes:2005qx,Zohar:2014qma,Klco:2019evd}.
The error in this approach depends on how strongly the dynamics populates the discarded flux sectors~\cite{Ciavarella:2025tdl}.
Recent work in this direction uses plaquette operators to select states locally~\cite{Ciavarella:2025bsg} and exploits the electric basis to construct circuits for $SU(3)$ time evolution and ground-state preparation~\cite{Balaji:2025afl,Balaji:2025yua}.
In the loop-string-hadron formulation of $SU(2)$, one first solves the non-Abelian Gauss law locally and then truncates the occupation numbers of the resulting states~\cite{Raychowdhury:2018osk}.
Quantum link models realize continuous local gauge symmetry while assigning a finite-dimensional Hilbert space
to each link~\cite{Chandrasekharan:1996ih,Brower:1997ha}.
A finite set of admissible representations also appears in
$q$-deformed lattice gauge theories at suitable roots of unity,
effectively making the Hilbert space of each gauge link
finite-dimensional~\cite{Zache:2023dko}. 
Recent studies have explored mixed bases that keep the
eigenvalues of Wilson loop matrices as continuous variables
while projecting the eigenvector dependence of the quantum
state onto generalized spherical harmonics labeled by the electric quantum numbers~\cite{DAndrea:2026oxe}. 
This mixed-base approach may allow for more efficient Hilbert-space truncations at weak coupling.

A natural choice of link values for the finite set is a finite crystal subgroup $H$ of $G$ where
closure under multiplication and inversion guarantees an exact local $H$ gauge symmetry while the highly symmetric distribution
of its elements over the group space minimizes directional bias in approximating the continuous group.
Then multiplying an arbitrary element $h\in H=\{U_1,\cdots U_K\}$ by the gauge link variables $U_i$ induces a permutation over the $K$ elements in $H$, i.e., $hU_i=U_j\in H$. 
This permutation property underlies the construction of
quantum circuits for finite gauge groups~\cite{Bender:2018rdp,Lamm:2019bik,Alam:2021uuq}. 
For $SU(2)$, explicit circuits are available for the binary tetrahedral, octahedral and icosahedral groups~\cite{Gustafson:2022xdt,Gustafson:2023kvd,Lamm:2024jnl}.
For the 108-element subgroup $\Sigma(36\times3)$ of $SU(3)$, the inversion, multiplication, trace, and Fourier transform gates have been successfully designed in~\cite{Gustafson:2024kym} using either eight qubits or three qutrits and two qubits per link construction. 
Subsequent work developed fast non-Abelian Fourier transforms~\cite{Murairi:2024xpc} and an encoding in a pair of qudits of dimensions 27 and 4~\cite{Bitnaya:2026efo}.
Quantum gate constructions have now extended to the larger subgroups $\Sigma(72\times3)$ and $\Sigma(216\times3)$~\cite{Perez:2025cxl,Gustafson:2026bkx} and to interactions with staggered and Wilson fermions~\cite{Hidalgo:2026saa}.

The approximation errors of the subgroup approach in simulating the continuous theory depend crucially on the coupling strength.
Let $U_p$ denote the ordered product of link matrices around an elementary square, or plaquette.
In Wilson's lattice formulation of pure $SU(N)$ Yang--Mills
theory, each plaquette $p$ contributes
$\beta[1-\operatorname{Re}\Tr U_p/N]$ to the action. 
At weak coupling (large $\beta$), the distribution of $U_p$
becomes increasingly concentrated near the identity.
The smallest nonzero plaquette action $\beta\Delta_H$ is determined by the elements closest to the unitary matrix as
$$
 \Delta_H=\min_{\substack{h\in H\\h\ne\mathbf{1}}}
 \left(1-\frac{1}{N}\operatorname{Re}\Tr h\right).
$$
At sufficiently large $\beta$, almost all nontrivial contributions from the plaquettes in the continuous theory come from group elements near the identity. In this case, the small fluctuations
present in the continuous theory are lost in the subgroup
approximation, where the identity overwhelmingly dominates
the plaquette distribution since $e^{-\beta\Delta_H}\ll 1$.
This suppression of fluctuations is known as freezing. 
For $U(1)$ one can make the gap arbitrarily small by increasing the size of the symmetric cyclic subgroup $\mathbb Z_n$~\cite{Creutz:1979zg,Horn:1979fy}.
The angular spacing is $2\pi/n$, so that $\Delta_{\mathbb Z_n}=1-\cos(2\pi/n)$ decreases as $1/n^2$ for large $n$.
There is, however, no analogous symmetric subgroups for $SU(2)$ or $SU(3)$ with arbitrarily fine coverage of
the entire group manifold~\cite{Hartung:2022hoz}.
Earlier studies~\cite{Petcher:1980cq} have identified a range of couplings over which the binary icosahedral group reproduced the continuous $SU(2)$ theory predictions with good accuracy.
Finite subgroups were also used in the early years of lattice calculations with fermions when computing resources are highly constrained~\cite{Weingarten:1980hx,Weingarten:1981jy}.
The first-order freezing transition in each of the five crystal-like $SU(3)$ subgroups was soon observed in~\cite{Bhanot:1981xp} employing the Wilson action.
Although $SU(3)$ has families of finite subgroups of unbounded size~\cite{Grimus:2013apa,Jurciukonis:2017mjp}, increasing their order does not yield arbitrarily fine coverage of the group manifold, as these elements are not uniformly distributed. 
One way to alleviate the freezing problem is to change the lattice action while keeping the subgroup fixed.
For the largest crystal $SU(3)$ subgroup $S(1080)$, a modified plaquette
action was introduced to delay the onset of freezing to
larger values of $\beta_0$, thus allowing simulations
at lattice spacings as small as $0.08\,\mathrm{fm}$%
~\cite{Alexandru:2019nsa}. 
The subsequent extrapolations of the low-lying glueball masses were consistent with the corresponding $SU(3)$ results~\cite{Alexandru:2021jpm}.
Another approach exploits the effective actions, which, for a given subgroup, can be derived by integrating out fluctuations around its individual elements~\cite{Flyvbjerg:1984dj,Ji:2020kjk} or by matching the character expansions between the full and discrete groups~\cite{Ji:2022qvr}.
A complementary test is to vary the color representation of a static source.
In Ref.~\cite{Assi:2024pdn}, it was found that the static potentials closely followed Casimir scaling for several $SU(3)$ representations that remain irreducible in $S(1080)$, with larger deviations in other channels observed.

A second possibility is to give up the closure requirement under multiplication, hence making the underlying collection of continuous group elements into a general subset.
This was investigated in~\cite{Lisboa:1982ji,Lisboa:1982jj} by including elements midway between neighboring elements of $S(1080)$ in the $SU(3)$ manifold.
Later studies also used discrete group elements to approximate existing gauge configurations generated with the full $SU(2)$ group and evaluated observables
using ordinary matrix multiplication within the discrete group~\cite{Hackett:2018cel} showing good agreements.
By generating configurations directly on finite subsets of $SU(2)$, it
was shown in~\cite{Hartung:2022hoz} that a generalized Fibonacci lattice was particularly effective at postponing freezing to larger values of $\beta$.
For a collection of nonuniformly distributed group elements they assigned to each element the Haar volume of its Voronoi cell, the regional structure of the group manifold closest to that point.
In the Hamiltonian formulation, related discretizations of $SU(2)$ have been used to construct the electric field operators and to study the implementation of Gauss's law~\cite{Jakobs:2023lpp,Romiti:2023hbd,Jakobs:2025rvz}.

For real-time applications, one must also understand how the digitization error behaves in the Hamiltonian limit, in which the temporal lattice spacing vanishes at fixed spatial separations~\cite{Carena:2021ltu,Carena:2022hpz}.
For example, studies of the $\mathbb Z_n$ approximations to $U(1)$ in $2+1$ dimensions on anisotropic lattices have uncovered appreciable deviations from the continuous theory in this limit even outside the frozen regime~\cite{Pasztor:2026pte}.

The persistence of deviations outside the frozen regime suggests that the onset of freezing alone is insufficient to assess the accuracy of a digitization scheme. In this work, we propose a construction that extends a finite subgroup of $SU(N)$ by a suitably chosen left coset and the inverses of its elements, thereby improving the coverage of the group manifold. The selection of the link matrices is subsequently adjusted at fixed set size to reproduce two short-distance observables of the continuous theory. Since the resulting set needs not be closed under matrix multiplication, the choice of how to evaluate matrix products introduces an additional source of uncertainty in the discretization.

Finite-volume Euclidean simulations in two-dimensional $U(1)$ and four-dimensional $SU(2)$ allow us to distinguish the effects of enlarging the link set from those of optimizing its elements at a given value of $\beta$. In the non-Abelian case, particular attention is given to the consequences of mapping matrix products back onto the finite set, both in the gauge action and in the measurement of Wilson loops. A central question is whether the improvement achieved at short distances extends to other physical observables. To address this question, we examine larger Wilson loops, the topological charge distribution under the Wilson flow, and pseudoscalar correlation functions constructed from valence-quark propagators.


The remainder of this paper is organized as follows. Sec.\ref{sec:theory} describes the construction and optimization of the finite link sets. Sec.\ref{sec:results} presents the numerical results for two-dimensional $U(1)$ and four-dimensional $SU(2)$ lattice gauge theories. Sec.\ref{sec:summary} summarizes our findings and discusses prospects for extending the approach to $SU(3)$. Further details of the numerical simulations and supplementary analyses are provided in Appendix~\ref{app:records}.

\section{Construction and training}\label{sec:theory}

\subsection{Finite subsets from cosets}

Let $H\subset SU(N)$ be a finite subgroup. For candidate link matrices $U,U'\in SU(N)$, we use the Frobenius distance $d(U,U')$ normalized by $\sqrt N$. The covering radius of $H$ is the greatest distance from a group element to its nearest neighbor $h$ in $H$. An element $R_\star$ attaining this maximum is the center of a largest open ball disjoint from $H$. It satisfies
\begin{equation}
 d(U,U')=\frac{\lVert U-U'\rVert_F}{\sqrt N},\quad
 R_\star\in\underset{U\in SU(N)}{\arg\max}\,\min_{h\in H}d(U,h).
\label{eq:seed}
\end{equation}
Left multiplication of $H$ by $R_\star$ gives the coset $R_\star H$. We take its union with $H$ and with the inverses of the coset elements to form the initial link set $\D_0$,
\begin{equation}
 \D_0=H\cup R_\star H\cup HR_\star^{-1}.
 \label{eq:coset}
\end{equation}
Since $(R_\star H)^{-1}=HR_\star^{-1}$, a reversed link is again an allowed link. Right multiplication by an element of $H$ permutes $H$ and preserves distances, so each element of $R_\star H$ has the same distance to $H$ as $R_\star$. Inversion also preserves this distance. The union counts coincident matrices once. Its products can lie outside the union. In practice, the numerical search yields a candidate for $R_\star$ without certifying a global maximum.

For $U(1)$, $d$ is the chord distance between elements. For a positive integer $n$, the cyclic subgroup $\mathbb Z_n$ consists of the phases $e^{2\pi\mathrm{i}j/n}$ with $j=0,\ldots,n-1$. The midpoint $R_\star=e^{\mathrm{i}\pi/n}$ of the first arc and its inverse generate the same coset. Equation~\eqref{eq:coset} therefore gives $\mathbb Z_{2n}$. Iteration halves the angular spacing at each step. Deforming elements at fixed $n$ offers a separate test of how much can be gained at a fixed number of link values.

\subsection{Gauge action and integration measure}

Write $\D=\{U_i\}_{i=1}^{K}$ for the $K$ distinct allowed matrices. The Voronoi cell of $U_i$ consists of group elements closest to $U_i$ according to the distance $d$. Its volume in the normalized Haar measure gives the integration weight $w_i$~\cite{Hartung:2022hoz}.  For the $SU(2)$ coset sets and their deformations, we estimate each weight by the fraction of Haar samples in the cell. For $U(1)$, we use the cell's arc length divided by $2\pi$. Write $U_\ell$ for the matrix on a positive link $\ell$. For the projected product $\star$, let $\ell_1,\ldots,\ell_4$ denote the four links of a plaquette $p$ in their positive orientations. For lattice directions $\mu<\nu$, we traverse $p$ in the order $+\mu,+\nu,-\mu,-\nu$, starting at the chosen base site. Its matrix $P_p$ is
\begin{equation}
\begin{gathered}
 P_p=\bigl((U_{\ell_1}\star U_{\ell_2})\star U_{\ell_3}^{\dagger}\bigr)
       \star U_{\ell_4}^{\dagger}, \quad U_i\star U_j=\Pi_{\D}(U_i U_j),
\end{gathered}
\label{eq:product}
\end{equation}
where the projection $\Pi_{\mathcal{D}}$
assigns each group element $U$ to the closest one $U_i\in\mathcal{D}$, and can make the multiplication nonassociative. Consequently, $P_p$ depends on chosen path order and base point on the lattice. 

Let $\beta$ denote the bare lattice coupling and $i_\ell$ the index of the matrix on link $\ell$. For $U(1)$, the normalized trace below is simply the plaquette phase factor. The action $S$ and the probability of a configuration, normalized by the partition function $Z$, are
\begin{equation}
\begin{gathered}
 S=\beta\sum_p\left(1-\frac{\operatorname{Re}\Tr P_p}{N}\right),\\
 \Pr(\{i_\ell\})=Z^{-1}\left(\prod_\ell w_{i_\ell}\right)e^{-S},
\end{gathered}
\label{eq:ensemble}
\end{equation}
where the sum includes each elementary square once with the chosen orientation. A single-link heatbath draws a new link from its conditional distribution with the other links fixed. The update evaluates each affected plaquette with the varied link in its original position because a cyclic rearrangement can change the projected product. With Eq.~\eqref{eq:product} we obtain the projected action. Ordinary multiplication gives the Wilson action with links in $\D$, but their products need not be in $\D$. A finite set of allowed links can be mapped outside itself by local $SU(N)$ transformations. Interpreting long-distance correlations requires testing local gauge symmetry and reflection positivity, the Euclidean condition for a Hilbert space with positive norm.

We denote projected multiplication by P and ordinary multiplication by O. The first letter specifies the product in the action and the second the product in the loop measurement. For example, P/O means that we generate fields with the projected action and measure loops with ordinary products. Thus P/P projects after every multiplication in both calculations, whereas O/O uses ordinary products throughout. All $U(1)$ results use O/O.

\subsection{Fitting the link matrices to observables}

For $SU(N)$ we vary the link matrices in inverse pairs. Let $U_i^{(0)}$ be an initial matrix and $\bar i$ the index of its inverse. For generator indices $b,c=1,\ldots,N^2-1$, choose traceless Hermitian generators $T^b$ normalized by $\Tr(T^bT^c)=\delta^{bc}/2$. Collect the real rotation parameters $\theta_i^b$ in $\bm\theta$. Summing the repeated index $b$, we vary one member of each distinct inverse pair according to
\begin{equation}
 U_i(\bm\theta)=e^{\mathrm{i}\theta_i^bT^b}U_i^{(0)},\qquad
 U_{\bar i}(\bm\theta)=U_i(\bm\theta)^{-1}.
 \label{eq:design}
\end{equation}
Self-inverse elements remain fixed. This parametrization preserves unitarity, unit determinant and exact link reversal. After displacement, we recompute the weights and the projected multiplication table. The new positions need no longer form cosets.

For a set of observables $\mathcal O$ and a set of training couplings $\mathcal B$, denote the finite-set prediction for observable $O$ by $O_{\D}(\beta;\bm\theta)$ and its nonzero continuous-group target by $O_{\rm ref}(\beta)$. The training loss $L$ weights all observable--coupling pairs equally,
\begin{equation}
 L(\bm\theta)=\frac{1}{|\mathcal O|\,|\mathcal B|}
 \sum_{O\in\mathcal O}\sum_{\beta\in\mathcal B}
 \left[\frac{O_{\D}(\beta;\bm\theta)-O_{\rm ref}(\beta)}
 {O_{\rm ref}(\beta)}\right]^2 .
 \label{eq:loss}
\end{equation}
For $SU(2)$, we minimize the P/P loss by simultaneous perturbation stochastic approximation (SPSA)~\cite{Spall:1992zpp}. Independent random signs perturb all coordinates at once. Two losses evaluated at opposite perturbations with common random numbers give an estimate of the update direction. A bounded rotation limits the displacement, and proposed sets with points too close together or cells of insufficient weight are rejected. Validation evaluates the same relative loss on independent Markov chains.

The construction and the fit extend directly to $SU(N)$ for any $N\geq2$. The distance to $H$ in Eq.~\eqref{eq:seed} is continuous on the compact group $SU(N)$, so a maximizing representative exists for every finite subgroup. Equation~\eqref{eq:coset} gives a set closed under inversion, and the generator update of Eq.~\eqref{eq:design} preserves that property and keeps the matrices in $SU(N)$. The numerical tests below concern $U(1)$ and $SU(2)$. For $N\geq3$, the cost of finding $R_\star$ and estimating the Voronoi weights, and the accuracy of the fitted observables, remain to be tested.

\section{Numerical results}
\label{sec:results}

Table~\ref{tab:ensembles} identifies the link sets, fits and statistics. The subscripts A, B and C denote periodic lattices of size $16\times16$, $8^3\times16$ and $16^3\times32$, respectively. A link set, a geometry, a coupling and a choice of action specify an ensemble. U1 and SU2 denote continuous $U(1)$ and $SU(2)$, respectively. Z6 and Z12 denote the cyclic subgroups $\mathbb Z_6$ and $\mathbb Z_{12}$.
D6 and D12 denote the sets obtained by fitting the positions of the six and twelve elements, respectively. Hot starts initialize the links randomly and cold starts set them to the identity. One sweep updates each link once.

For $SU(2)$, we start from the binary tetrahedral, octahedral and icosahedral subgroups BT(24), BO(48) and BI(120), with the number in parentheses giving the order~\cite{Petcher:1980cq}. We write BI120 in ensemble names. Equation~\eqref{eq:coset} gives initial sets (seeds) of 48, 136 and 336 distinct matrices, respectively. The 48-element seed has the same matrices as BO(48) but uses estimated Voronoi weights. We denote the sets fitted using Eqs.~\eqref{eq:design} and \eqref{eq:loss} by D48, D136 and D336. We compare each seed with its fitted set at fixed size. Appendix~\ref{app:records} specifies the fits and run lengths used in the comparisons.

Let $W(r,s)$ be the mean real Wilson loop for a rectangle with side lengths $r$ and $s$ in lattice units, averaged over configurations, loop origins and the specified planes. The two training observables are the plaquette energy $E_0$ and the Creutz ratio $\chi(2,2)$. A Creutz ratio $\chi(r,s)$ combines four neighboring rectangles to cancel loop contributions proportional to the perimeter. For integer $r,s\geq2$ in the ratio,
\begin{align}
 E_0 &= 1-W(1,1), \label{eq:plaq-observable}\\
 \chi(r,s) &=
 -\ln\!\frac{W(r,s)\,W(r-1,s-1)}
              {W(r,s-1)\,W(r-1,s)} .
 \label{eq:creutz-observable}
\end{align}
We also write $\chi_{22}$ for $\chi(2,2)$. We keep $W(r,s)$ and $W(s,r)$ separate because projection can distinguish the two orientations. We use $\mathcal O=\{E_0,\chi(2,2)\}$ in the loss of Eq.~\eqref{eq:loss}. The reference is the continuous-group result at the same coupling and volume. We evaluate the loss again on independent measurements to test the fit.

We split each Markov chain into halves of length $n_{\rm h}$. Let $v_{\rm w}$ be the mean of the sample variances within these halves and $v_{\rm b}$ the sample variance of their means. The basic split-chain statistic is $\widehat R=\sqrt{1-1/n_{\rm h}+v_{\rm b}/v_{\rm w}}$. Values near one indicate similar sampling across the halves. For the independent $SU(2)$ comparisons we use the rank-normalized and folded form of Ref.~\cite{Vehtari2021}. The Creutz-ratio diagnostic uses a series obtained by linearizing Eq.~\eqref{eq:creutz-observable} in the loop means (Appendix~\ref{app:records}). For gauge observables we flag $\widehat R>1.01$ or an effective sample size below 100. We estimate uncertainties by omitting one block of consecutive measurements at a time and recomputing the observable (blocked jackknife).

\onecolumngrid
\begin{inlinetable}
\caption{Ensembles and finite-volume references. The $SU(2)$ fits start from the coset sets of Eq.~\eqref{eq:coset}. For U1, Z6 and Z12 the counts describe the simulations, while Fig.~\ref{fig:u1} uses analytic values. Counts give the number of independent chains times the retained measurements or fields per chain at each tested coupling and sampled action. They are not effective sample sizes.}
\label{tab:ensembles}
\small
\begin{ruledtabular}
\begin{tabular}{llcl}
Ensemble & Link set / fit & Lattice size & Measurements\\ \hline
\ens{U1}{A} & Continuous $U(1)$ & $16\times16$ & $4\times800$\\
\ens{Z6}{A} & Cyclic subgroup $\mathbb Z_6$
& $16\times16$ & $4\times800$\\
\ens{D6}{A} & Fit starting from $\mathbb Z_6$ & $16\times16$ & $4\times800$\\
\ens{Z12}{A} & $\mathbb Z_{12}$, the coset extension of $\mathbb Z_6$ & $16\times16$ & $4\times800$\\
\ens{D12}{A} & Fit starting from $\mathbb Z_{12}$ & $16\times16$ & $4\times800$\\
\hline
\ens{SU2}{B} & Continuous $SU(2)$& $8^3\times16$ & $4\times800$\\
\ens{BT24}{B} & Binary tetrahedral subgroup BT(24)& $8^3\times16$ & $4\times800$\\
\ens{BO48}{B} & Binary octahedral subgroup BO(48)& $8^3\times16$ & $4\times800$\\
\ens{BI120}{B} & Binary icosahedral subgroup BI(120)& $8^3\times16$ & $4\times800$\\
\ens{D48}{B} & Fit starting from the BT(24) coset seed & $8^3\times16$ & $4\times800$\\
\ens{D136}{B} & Fit starting from the BO(48) coset seed & $8^3\times16$ & $4\times800$\\
\ens{D336}{B} & Fit starting from the BI(120) coset seed & $8^3\times16$ & $4\times800$\\
\ens{SU2}{C} & Continuous $SU(2)$& $16^3\times32$ & $4\times1000$\\
\ens{BI120}{C} & Binary icosahedral subgroup BI(120)& $16^3\times32$ & $4\times1000$\\
\ens{D336}{C} & Fit starting from the BI(120) coset seed & $16^3\times32$ & $4\times1000$\\
\end{tabular}
\end{ruledtabular}
\smallskip
\begin{minipage}{\textwidth}\footnotesize
\end{minipage}
\end{inlinetable}
\twocolumngrid

\subsection{Wilson loops in \texorpdfstring{$U(1)$}{U(1)} and its discretizations}
Two-dimensional $U(1)$ lets us separate the gain from adding elements
from the gain from moving them at fixed set size. The coset extension of
$\mathbb Z_6$ is $\mathbb Z_{12}$. We fit the positions of the elements of $\mathbb Z_6$ at $\beta=2,4,6$ to obtain D6, and the elements of $\mathbb Z_{12}$ at $\beta=5,6,7,8,9,10$ to obtain D12. The fitted elements and their Voronoi weights are held fixed throughout the coupling scan.

The $U(1)$, $\mathbb Z_6$, and $\mathbb Z_{12}$ curves are exact finite-volume analytic results. For each observable, we plot the difference from the continuous $U(1)$ result divided by that result and expressed as a percentage. The same reference enters Eq.~\eqref{eq:loss}.

As $\beta$ increases, both observables for $\mathbb Z_6$ fall below the continuous values and approach zero as plaquette fluctuations are suppressed (Fig.~\ref{fig:u1}). At larger $\beta$, fitting the six elements reduces both discrepancies, but doubling their number has a much larger effect.

We evaluate Eq.~\eqref{eq:loss} at nine couplings outside both fits, $\beta=1,1.5,2.5,3,3.5,4.5,5.5,11, 12$.  The losses are $0.149$ for $\mathbb Z_6$, $0.0378$ for D6, $4.96\times10^{-4}$ for $\mathbb Z_{12}$ and $1.06\times10^{-4}$ for D12. The lower average loss for D12 relative to
$\mathbb{Z}_{12}$ arises primarily from the contributions
at the two largest couplings, $\beta=11$ and $12$, where the advantage of our construction becomes apparent. At smaller couplings, both the $\mathbb Z_{12}$ and $\mathrm{D12}$ reproduce the $U(1)$ results very well.

\onecolumngrid
\begin{inlinefigure}
\centering

\includegraphics[
width=\textwidth,
height=.55\textheight,
keepaspectratio
]{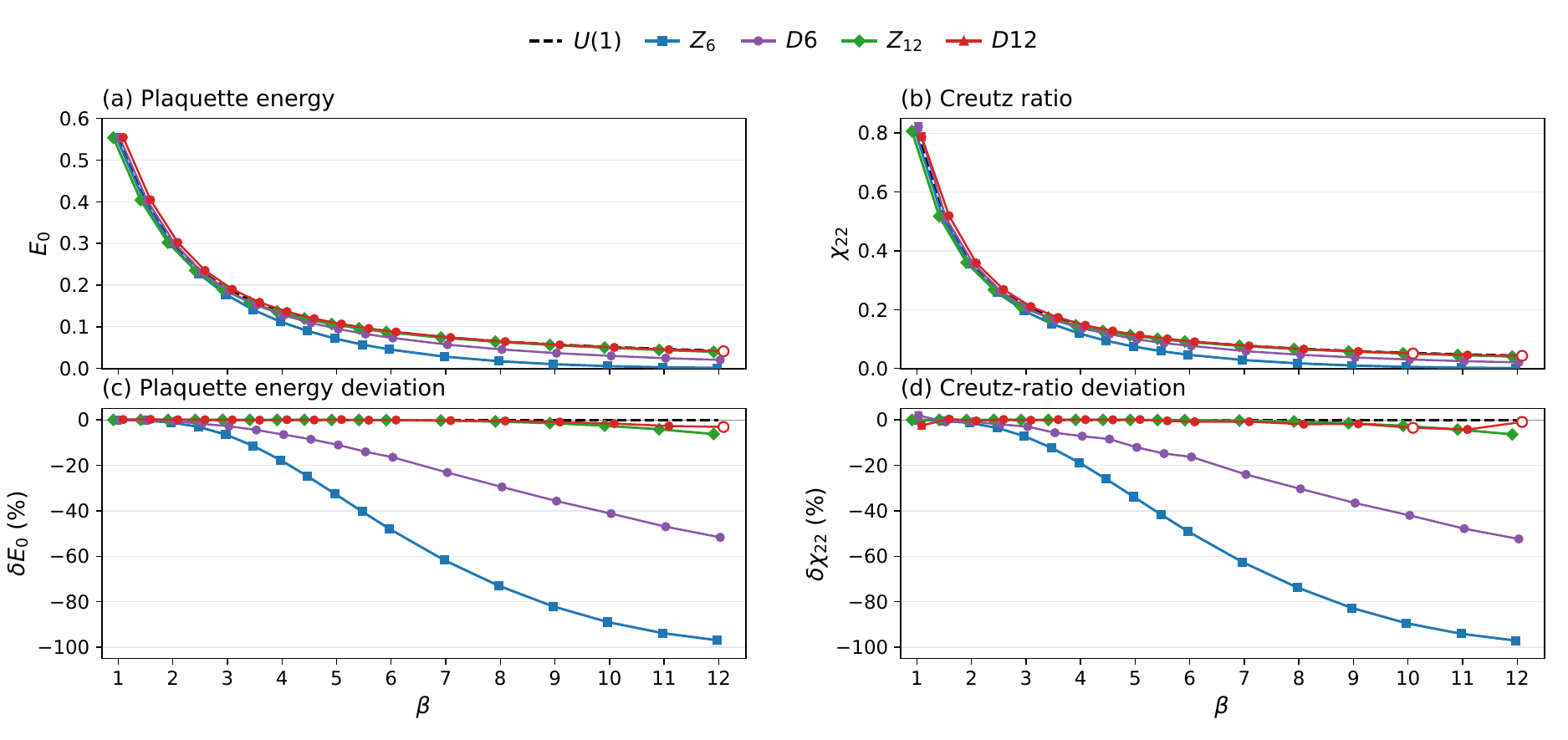}

\caption{Plaquette energy $E_0$ (a), Creutz ratio $\chi_{22}$ (b),
and their signed percentage deviations from the analytic finite-volume
$U(1)$ results (c,d) on the periodic $16\times16$ lattice. Blue squares
show the original subgroup \ens{Z6}{A}, green diamonds its coset
extension \ens{Z12}{A}, and purple circles and red triangles show the
fitted sets \ens{D6}{A} and \ens{D12}{A}, respectively. The
\ens{D6}{A} and \ens{D12}{A} sets are fitted at $\beta=2,4,6$ and
$\beta=5,6,7,8,9,10$, respectively. The dashed line and the two cyclic-subgroup curves are analytic. Each fitted-set point uses $4\times800$ measurements. Error bars give one jackknife standard error with blocks of 50 measurements.}
\label{fig:u1}
\end{inlinefigure}
\twocolumngrid

\subsection{Small \texorpdfstring{$SU(2)$}{SU(2)} loops with projected products}

We first vary the allowed link matrices while keeping the multiplication rule fixed. In Fig.~\ref{fig:gauge} the red D336 curve uses P/P throughout. For BI(120), projection leaves every product unchanged. The continuous $SU(2)$ curve provides the reference.

At the lower end of the $\beta$ range, BI(120) follows the continuous curves more closely than D336. Near $\beta=6$, both BI(120) observables fall sharply toward zero, as expected when plaquettes freeze near the identity. The open symbols indicate sampling problems, so these data do not establish a thermodynamic transition. D336 avoids the sharp drop. With P/P its plaquette energy stays above the continuous result and its Creutz ratio below it. The relative deviations grow in magnitude toward the upper end of the scan.

With the same fitted D336 matrices and weights on B at $\beta=6$, the deficit in $\chi(2,2)$ falls from $34\%$ with P/P to $0.25\%$ with O/O (Table~\ref{tab:product}). The relative deviation in $E_0$ changes from $+8.18\%$ to $-0.17\%$. Section~\ref{sec:products} separates the effects of projection in the action and in the measurement.

Figure~\ref{fig:common} compares each initial set with the fitted set of the same size. At $\beta=3.4$, fitting D136 brings $\chi(2,2)$ closer to the reference with little change in $E_0$. At $\beta=6$, both D336 observables are already well above zero before fitting. The fit slightly improves $\chi(2,2)$ but moves $E_0$ farther from the reference. The main difference from BI(120) at this coupling thus appears before the fit.

\onecolumngrid
\clearpage
\begin{inlinefigure}
\centering
\includegraphics[width=\textwidth,height=.52\textheight,keepaspectratio]{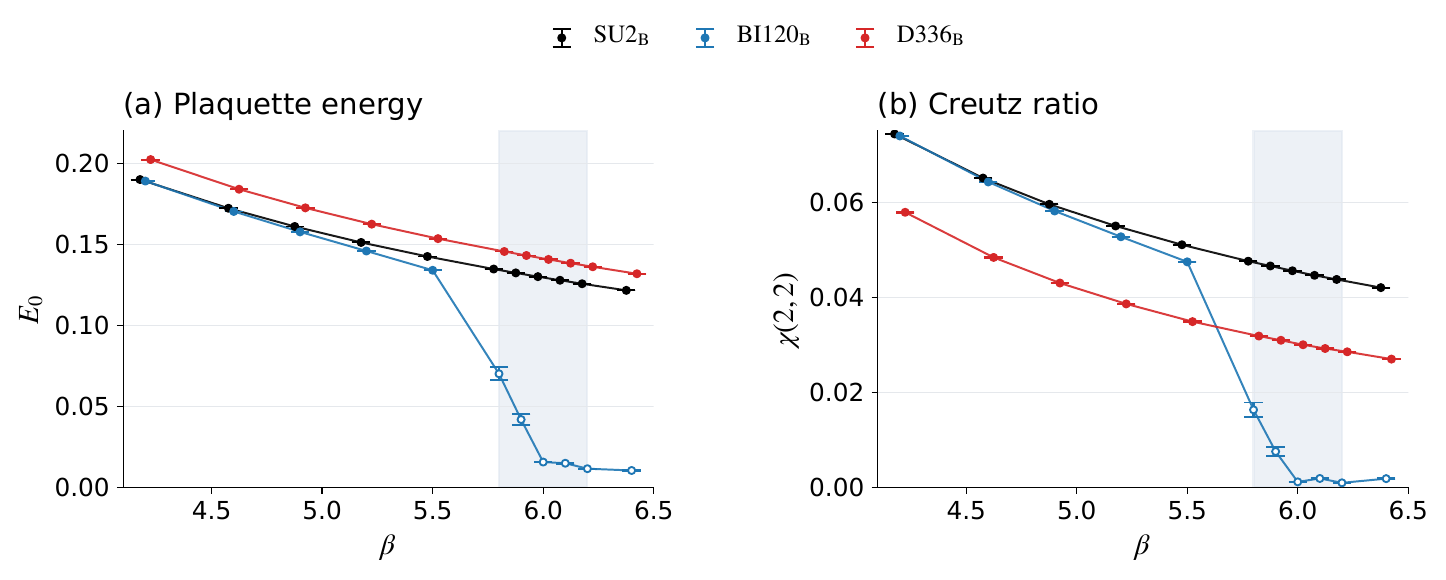}
\caption{Plaquette energy (a) and Creutz ratio (b) on B. The red curve is \ens{D336}{B} with P/P only. The O/O comparison at $\beta=6$ is given in Table~\ref{tab:product}. Black and blue denote \ens{SU2}{B} and \ens{BI120}{B}, respectively. Shading spans the three D336 training couplings $\beta=5.8,6,6.2$. Each point uses $4\times800$ measurements with blocks of 20. Points are slightly displaced horizontally for clarity.}
\label{fig:gauge}
\end{inlinefigure}
\noindent\begin{minipage}[t]{\journalcolumn}
\vspace{0pt}
\setlength{\parindent}{1em}
At $\beta=6$, D48 and D136 give near-zero values. Both were fitted at lower $\beta$, so their comparison with D336 does not isolate the effect of set size. In independent runs at the training couplings, fitting lowers the loss for D136 but raises it for D48.

\subsection{Ordinary and projected products on D336}
\label{sec:products}

Table~\ref{tab:product} separates two effects of projection on \ens{D336}{B} at $\beta=6$. Comparing P/P with P/O changes only how we measure loops on the same fields. In P/O, $E_0$ is determined by the measured plaquette and need not equal the mean contribution to the action per plaquette divided by $\beta$. Comparing P/O with O/O keeps the measurement fixed and changes the action used to generate the fields. Neither comparison involves a refit.

As a check on orientation dependence, we average the difference $\Delta W=W(1,2)-W(2,1)$ over the six lattice planes. The continuous ensemble on B provides a check on the effect of the unequal spatial and temporal extents. Throughout the scan, $\Delta W$ is positive for D336 with P/P and much smaller in magnitude for both continuous $SU(2)$ and BI(120) (Fig.~\ref{fig:aux}).

\end{minipage}\hfill
\begin{minipage}[t]{\journalcolumn}
\vspace{0pt}
\setlength{\parindent}{1em}
\begin{inlinetable}
\centering
\caption{Product comparison at $\beta=6$ on B, with $4\times800$ fields per sampled action. The first letter specifies the action and the second the loop measurement (P, projected; O, ordinary). All three observables use the indicated loop product. The P/P row gives the red D336 point in Fig.~\ref{fig:gauge}. P/O uses the same fields, and O/O uses a separate ensemble without refitting. Parentheses give one blocked-jackknife standard error in the last digits, using 20-measurement blocks.}
\label{tab:product}

\footnotesize\setlength{\tabcolsep}{2pt}

\resizebox{\columnwidth}{!}{%
\begin{tabular}{lccc}
\hline\hline
\shortstack[l]{Ensemble\\Action / loop} & $E_0$ & $\chi(2,2)$ & $\Delta W$\\
\hline\\[-3.2mm]
\shortstack[l]{\ens{SU2}{B}\\O/O} & $0.130041(12)$ & $0.045566(24)$
& $-0.000007(20)$\\[2pt]

\shortstack[l]{\ens{D336}{B}\\P/P} & $0.140684(14)$ & $0.030000(41)$
& $0.007659(23)$\\[2pt]

\shortstack[l]{\ens{D336}{B}\\P/O} & $0.145825(16)$ & $0.051948(33)$
& $0.000050(20)$\\[2pt]

\shortstack[l]{\ens{D336}{B}\\O/O} & $0.129816(13)$ & $0.045453(26)$
& $-0.000008(19)$\\[2pt]
\hline\hline
\end{tabular}%
}

\end{inlinetable}
At $\beta=6$, changing from P/P to P/O reduces $|\Delta W|$ by more than two orders of magnitude, but moves $\chi(2,2)$ from below the reference to above it. With O/O, both $E_0$ and $\chi(2,2)$ lie within $0.3\%$ of the continuous values, although the differences remain statistically resolved. Projecting only the measured loops on the O/O fields (O/P) gives $E_0=0.157498(14)$ and $\chi(2,2)=0.043776(38)$. Projecting the measured loops therefore lowers $\chi(2,2)$ much more on fields generated with the projected action than on those generated with the Wilson action. Its effect on $E_0$ changes sign.

\end{minipage}\par
\clearpage
\begin{inlinefigure}
\centering
\includegraphics[width=\textwidth,height=.52\textheight,keepaspectratio]{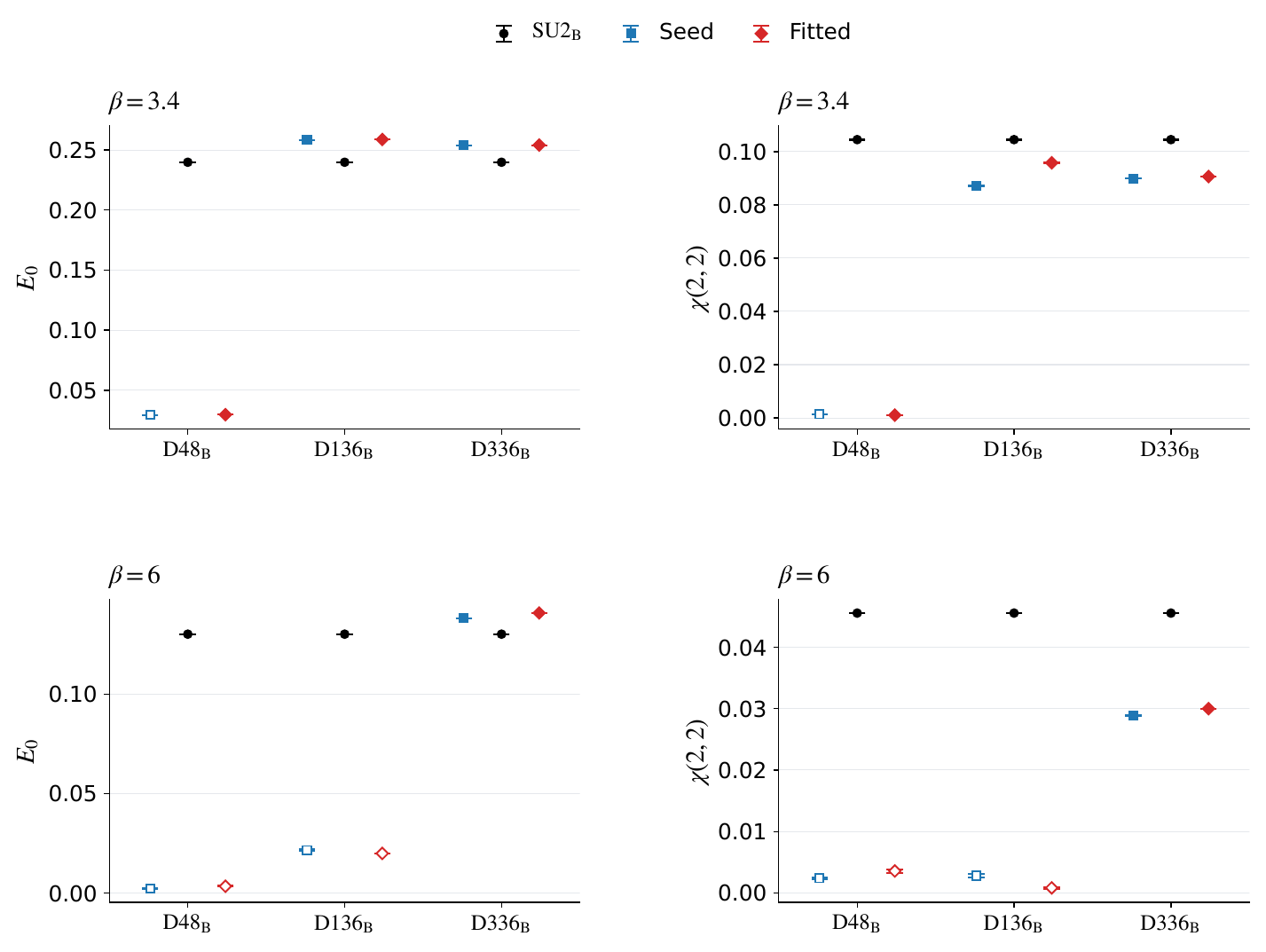}
\caption{Plaquette energies (left) and Creutz ratios (right) at $\beta=3.4$ (top) and $6$ (bottom). Blue squares and red diamonds distinguish coset seeds and fitted sets; black points give \ens{SU2}{B}. All results use geometry B. Both seeds and fitted sets use P/P, with $4\times800$ measurements per set and blocks of 20. Horizontal offsets separate the three estimates within each set.}
\label{fig:common}
\end{inlinefigure}
\twocolumngrid
Figure~\ref{fig:large} shows square loops of side length $R$ in lattice units on C, in spatial (SS) and spatial--temporal (ST) planes. For BI(120), the loops stay near unity and the Creutz ratios near zero. For D336 at $\beta=6, 6.2, 6.4$, O/O again reproduces the Creutz ratio. At larger $R$, however, the P/P lies significantly below the reference. Measuring ordinary loops on the projected ensembles (P/O) brings many of these larger loops closer to the reference. A bias common to neighboring loops can partly cancel in Eq.~\eqref{eq:creutz-observable}. Agreement of a small Creutz ratio alone therefore does not establish agreement of the string tension.

\subsection{Topological charge before and after Wilson flow}

Having used $E_0$ and $\chi(2,2)$ for fitting, we next examine the fitting using two additional observables: the topological charge and the valence pseudoscalar correlator. For the fitted sets we use configurations generated with the projected action on lattice B. The O/O comparison in Sec.~\ref{sec:products} does not cover these observables.

In the unit-quaternion representation of $SU(2)$, let $\bm q_{\mu\nu}(x)$ be the three vector components of the clover at site $x$, the sum of the four equally oriented plaquettes in the plane of directions $\mu$ and $\nu$. We form these plaquettes with ordinary products. With coordinates $0,1,2$ spatial and 3 temporal, the clover charge $Q$ is
\begin{equation}
\begin{split}
 Q=\frac{1}{32\pi^2}\sum_x\big[&
 \bm q_{01}(x)\cdot\bm q_{23}(x)
 -\bm q_{02}(x)\cdot\bm q_{13}(x)\\
 &+\bm q_{03}(x)\cdot\bm q_{12}(x)\big].
\end{split}
\label{eq:clover-observable}
\end{equation}

\onecolumngrid
\begin{inlinefigure}
\centering
\includegraphics[width=\textwidth,height=.85\textheight,keepaspectratio]{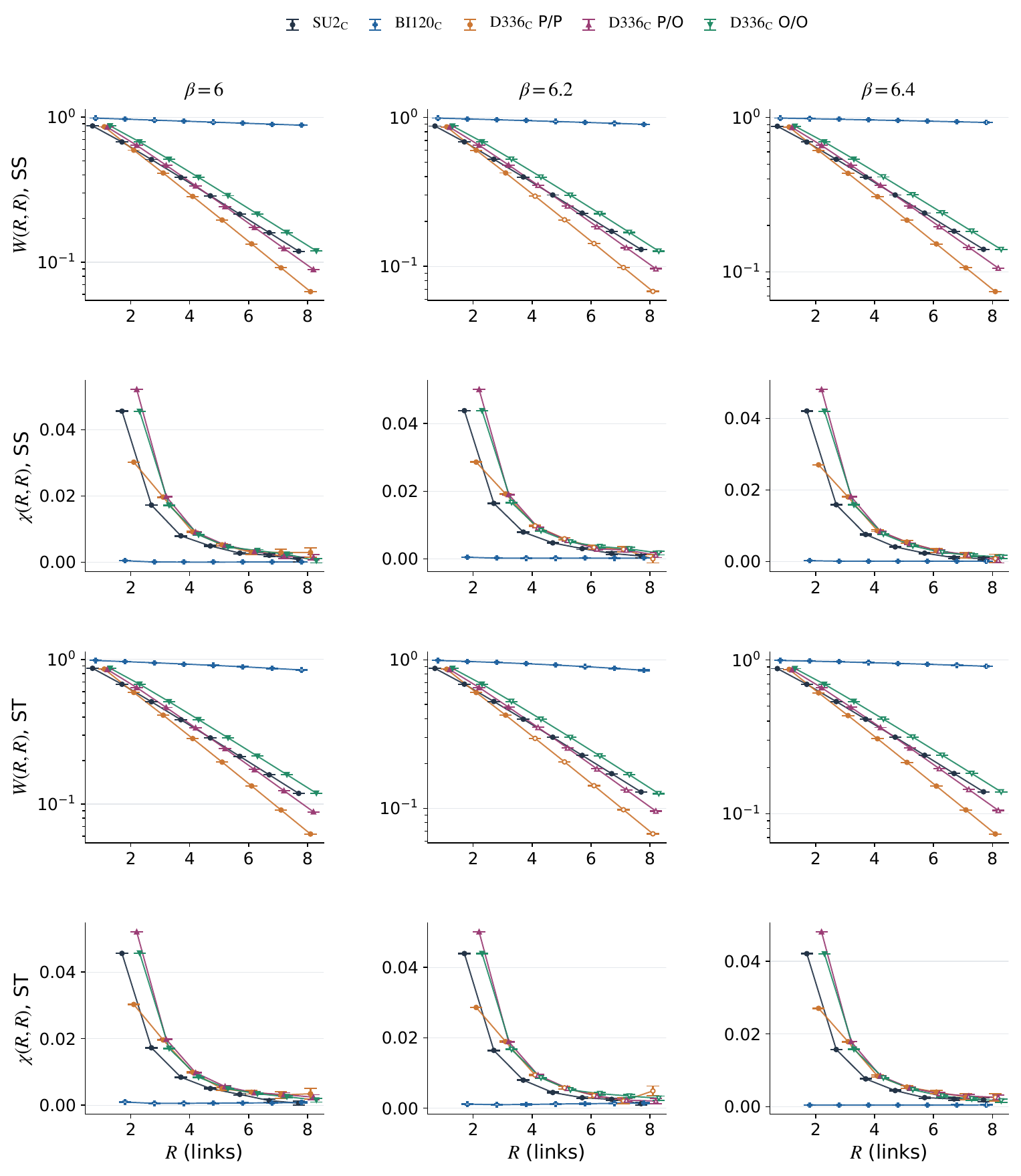}
\caption{Square Wilson loops and Creutz ratios on C in spatial (SS) and spatial--temporal (ST) planes. Columns correspond to $\beta=6,6.2,6.4$. The side length $R$ is in lattice units. D336 P/P, P/O and O/O share fields. BI120 samples use $4\times1000$ measurements;  Bars use 50-measurement blocks. Ratios satisfy the positivity checks of Appendix~\ref{app:records}; open markers flag sampling diagnostics. Horizontal offsets distinguish overlapping series; ticks give the true parameter values.}
\label{fig:large}
\end{inlinefigure}

\clearpage
\begin{columnfigure}
\centering
\includegraphics[width=.95\columnwidth]{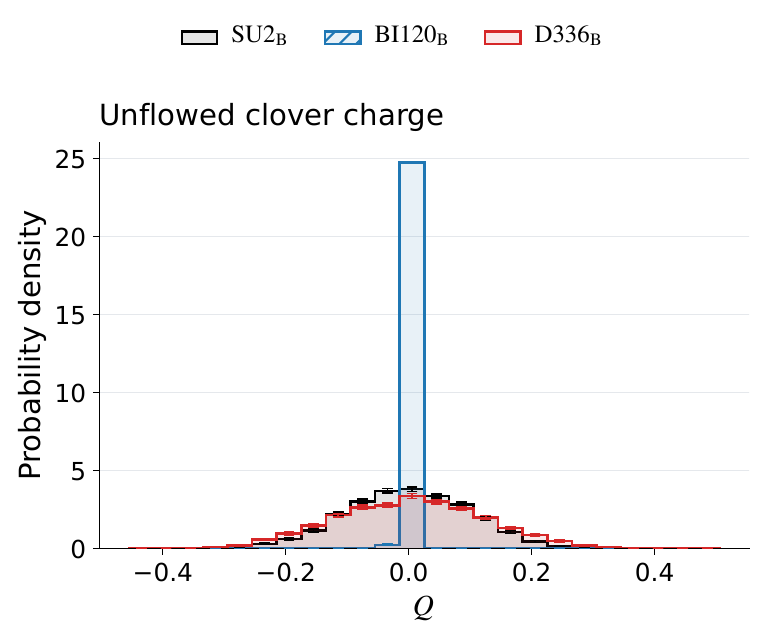}
\caption{Probability density of the unflowed clover charge at $\beta=6$ on \ens{SU2}{B}, \ens{BI120}{B} and \ens{D336}{B}. All three histograms use the same bins and $4\times800$ configurations each. We use ordinary products and do not round $Q$ to an integer. Error bars use blocks of 20 configurations.}
\label{fig:raw}
\end{columnfigure}\hfill
\begin{minipage}[t]{\journalcolumn}
\vspace{0pt}
\setlength{\parindent}{1em}
Before Wilson flow, the charge distribution at $\beta=6$ peaks sharply at zero for BI(120) (Fig.~\ref{fig:raw}). The D336 distribution is much closer to the continuous one, although slightly broader. Short-distance fluctuations contribute to the unflowed charge. Its width alone therefore cannot establish agreement in the topological susceptibility, defined as the variance of the topological charge divided by the four-volume.

To reduce short-distance fluctuations, we apply Wilson flow in continuous $SU(2)$ without projection~\cite{Luscher:2010iy}. The links evolve along the negative gradient of the Wilson action. With lattice spacing $a$ and flow time $t_f$, we write $\tau=t_f/a^2$. Figure~\ref{fig:aux} illustrates the evolution of individual configurations at 41 flow times $\tau=0,0.05,\ldots,2$.

After flow to $\tau=1$, the distributions for D136 at $\beta=3.4$ and D336 at $\beta=6$ are concentrated near zero but remain broader than the corresponding continuous distributions (Fig.~\ref{fig:flow}, bottom row). Both panels show $10^3 Q(1)$; the relative difference in width is larger for D136. At $\beta=2.4$, the D48 and continuous distributions overlap closely. Equal $\tau$ fixes the smoothing radius in lattice units. A comparison at a common physical radius requires a determination of the lattice spacing.

\end{minipage}\par
\begin{inlinefigure}
\centering
\includegraphics[width=\textwidth,height=.475\textheight,keepaspectratio]{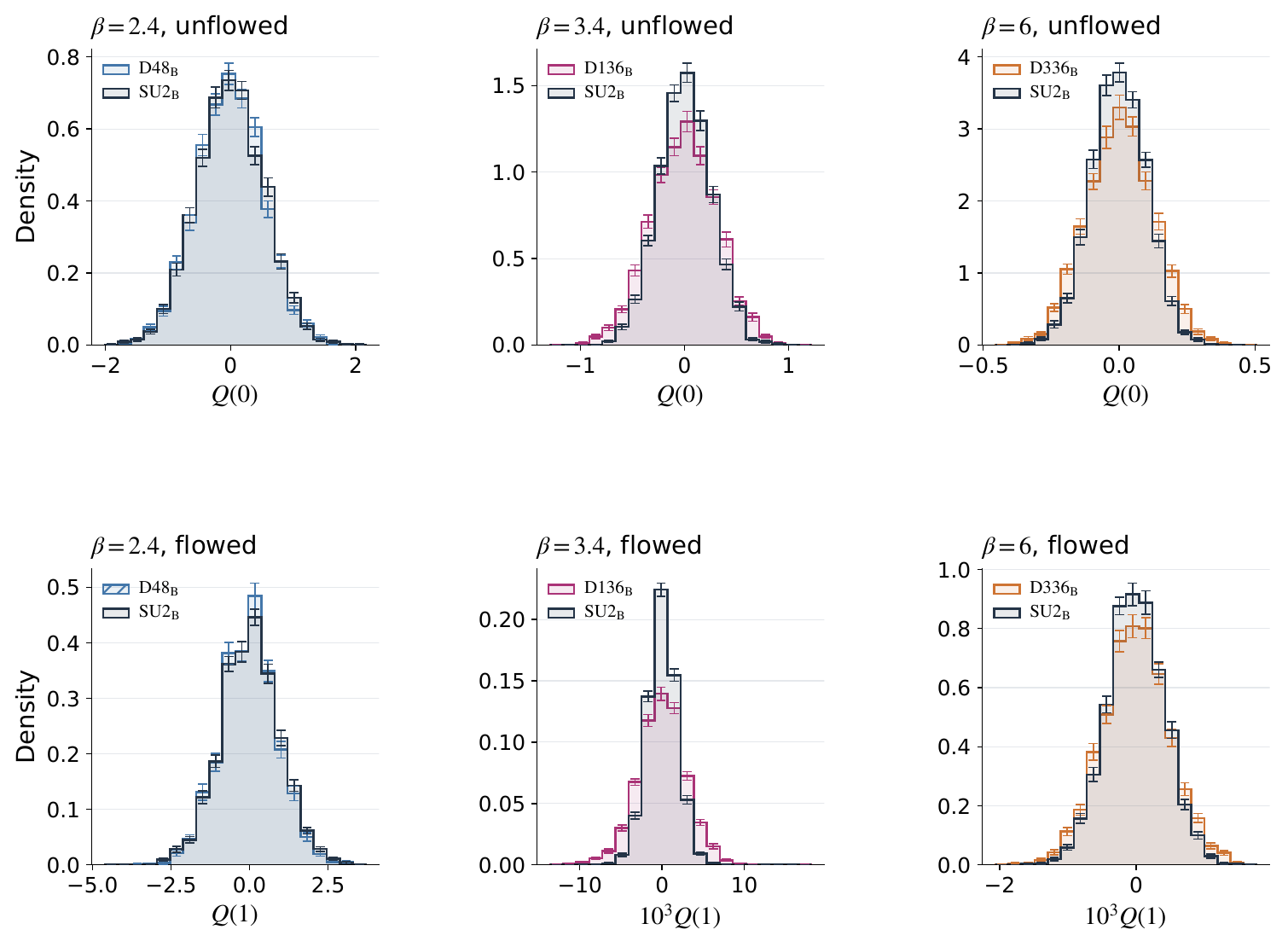}
\caption{Wilson flow for fitted \ens{D48}{B} at $\beta=2.4$, fitted \ens{D136}{B} at $\beta=3.4$ and \ens{D336}{B} at $\beta=6$, each with the projected action and compared with its continuous reference. The rows show the charge distributions before flow (top) and at $\tau=1$ (bottom), without rounding to integers. The flowed $\beta=2.4$ panel uses $Q(1)$, while the $\beta=3.4$ and 6 panels use $10^3Q(1)$. Each sample contains $4\times800$ fields. Bars use 50-field blocks (250 sweeps).}
\label{fig:flow}
\end{inlinefigure}
\clearpage
\begin{inlinefigure}
\centering
\includegraphics[width=\textwidth,height=.555\textheight,keepaspectratio]{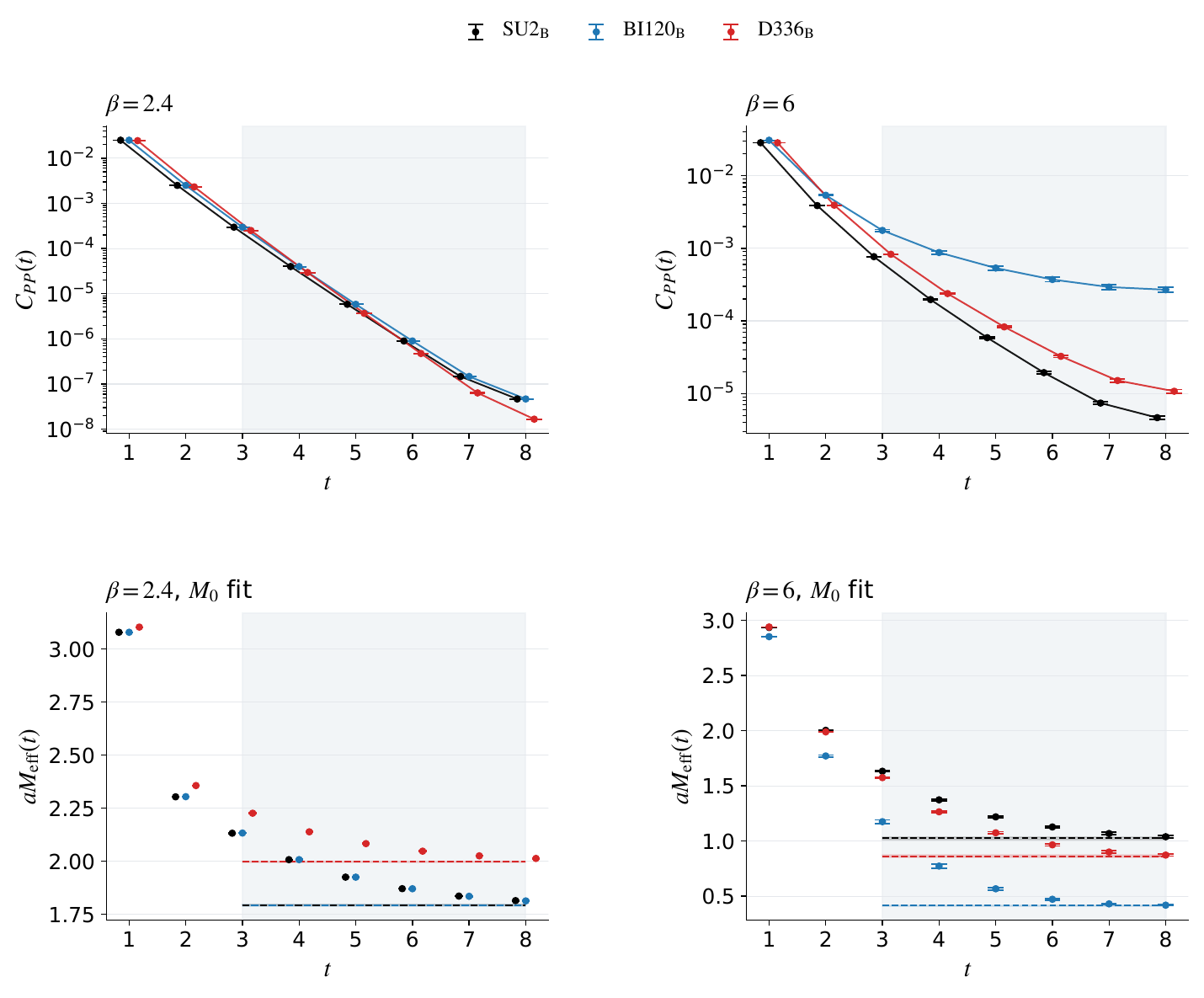}
\caption{Reflection-averaged pseudoscalar correlators (top) and effective masses $aM_{\mathrm{eff}}(t)$ with correlated two-state fit bands for $aM_0$ (bottom), for SU2 (black), BI120 (blue) and \ens{D336}{B} (red) at $\beta=2.4$ (left) and $\beta=6$ (right), with $am_0=0.20$. Each sample contains $4\times800$ fields; D336 fields use the projected action and the Dirac operator uses ordinary link matrices. The horizontal coordinate is the time separation $t$. Light shading marks the fit window $t=3,\ldots,8$; the horizontal bands extend one standard error on either side of the fitted $aM_0$. Bars use 20-field blocks. At $\beta=2.4$, $aM_{\mathrm{eff}}$ of $\mathrm{BI120}$ agrees with the SU2 reference within uncertainties (lower-left panel).}
\label{fig:corr}
\end{inlinefigure}
\twocolumngrid
\subsection{Pseudoscalar correlators and effective masses}

We use a valence quark correlator to test the finite link sets with an observable outside the small-loop fit. We compare the correlators directly and examine how the fitted masses depend on the bare quark mass, the initial gauge fields and the fit interval.

On \ens{SU2}{B}, \ens{BI120}{B} and \ens{D336}{B} at $\beta=2.4$ and $\beta=6$, we invert the periodic Wilson--Dirac operator with bare quark mass $m_0$ set by $am_0=0.2$ and Wilson parameter one. D336 fields use the projected action, and the Dirac operator uses ordinary link matrices. For two degenerate valence flavors $q_1,q_2$, we use the pseudoscalar density $\bar q_1\gamma_5 q_2$, with $\gamma_5$ the Euclidean chirality matrix. Let $G(\bm x,t;0)$ be the propagator from the origin to spatial position $\bm x$ at Euclidean time separation $t$ in lattice units. The subscript $PP$ denotes a pseudoscalar source and sink. In the positive sign convention the connected correlator at zero spatial momentum is $C_{PP}(t)=\langle\sum_{\bm x}\|G(\bm x,t;0)\|_F^2\rangle$. The squared norm sums over spin and color at both ends, and the brackets denote the ensemble average.

We average the correlator at $t$ and $T-t$ for temporal extent $T=16$. We use a periodic two-state fit $C_{PP}^{\rm fit}(t)$ with positive amplitudes $A_j$ and masses $aM_j$ ordered as $0<aM_0\leq aM_1$ for $j=0,1$. We also compute the effective mass $aM_{\rm eff}(t)$ from adjacent time slices. The two expressions are
\begin{align}
 C_{PP}^{\rm fit}(t)
  &=\sum_{j=0}^1 A_j
     \big[e^{-aM_j t}+e^{-aM_j(T-t)}\big],
 \label{eq:psfit-observable}\\
 aM_{\rm eff}(t)
  &=\operatorname{arccosh}
    \frac{C_{PP}(t-1)+C_{PP}(t+1)}{2C_{PP}(t)} .
 \label{eq:meff-observable}
\end{align}
\begin{figure*}[!t]
\centering
\includegraphics[width=\textwidth,height=.52\textheight,keepaspectratio]{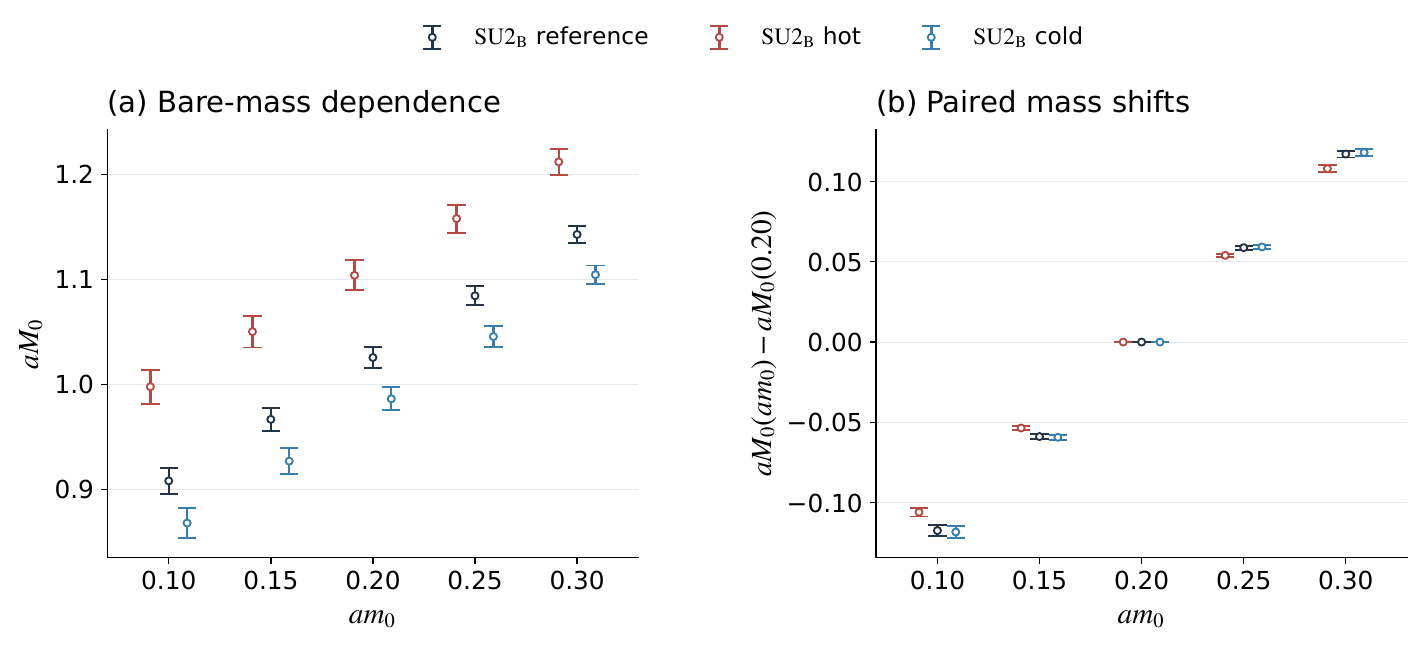}
\caption{Bare quark mass scan with Wilson fermions on \ens{SU2}{B} at $\beta=6$, using the same fields at all five masses. Black results use $4\times800$ fields; red hot and blue cold diagnostics each use $2\times800$. Left: fitting over $t=3,\ldots,8$. Right: paired shifts from the $t=3,\ldots,8$ fits relative to $am_0=0.20$, with the same 20-field blocks omitted at each mass. Bars give one standard error; open markers retain sampling or fit flags. Horizontal offsets distinguish overlapping series; ticks give the true parameter values.}
\label{fig:baremass}
\end{figure*}

We fit over $t=3,\ldots,8$. The correlated $\chi^2$ weights the residuals with the inverse of the regularized covariance matrix (Appendix~\ref{app:records}). Six time separations and four fit parameters give two nominal degrees of freedom (d.o.f.). In the bare-mass scan on \ens{SU2}{B} at $\beta=6$, all masses use the same $4\times800$ fields; hot and cold diagnostics each use the corresponding two-chain subset. The paired mass shifts retain the covariance between masses.

At $\beta=6$, the D336 correlator falls more slowly than its continuous counterpart and is about $2.31$ times as large at $t=8$ (Fig.~\ref{fig:corr}). The fitted $aM_0$ is smaller for D336 than for continuous $SU(2)$, but closer to the reference than the BI(120) result (Table~\ref{tab:mass}). At $\beta=2.4$, BI(120) closely follows the continuous correlator, while D336 gives a larger fitted mass. Equal bare Wilson quark masses do not guarantee equal renormalized masses.

At $\beta=6$, the correlators in the fit interval carry sampling warnings for all three ensembles. A small $\chi^2$ does not resolve these warnings.

\begin{table}[!htbp]
\caption{Two-state valence fits for Fig.~\ref{fig:corr}, with $am_0=0.20$ and $4\times800$ fields per row. D336 configurations were generated with the projected action. Errors use 20-field blocks and the fixed regularized covariance. The correlated two-state fits use the interval $t=3,\ldots,8$; six time separations and four fit parameters give two nominal degrees of freedom. Sampling and fit diagnostics are retained in Fig.~\ref{fig:corr}; conditional fit quality alone does not establish equilibration.}
\label{tab:mass}
\small
\setlength{\tabcolsep}{3pt}
\renewcommand{\arraystretch}{1.08}
\begin{ruledtabular}
\begin{tabular}{@{}llcc@{}}
$\beta$ & Ensemble & $aM_0$ & $\chi^2/\mathrm{d.o.f.}$ \\ \hline
6.0 & \ens{SU2}{B} & $1.0257(99)$ & 0.073 \\
    & \ens{BI120}{B} & $0.4140(33)$ & 0.002 \\
    & \ens{D336}{B} & $0.8626(89)$ & 0.052 \\
2.4 & \ens{SU2}{B} & $1.7936(18)$ & 0.29 \\
    & \ens{BI120}{B} & $1.7923(28)$ & 0.29 \\
    & \ens{D336}{B} & $1.9986(23)$ & 0.003 \\
\end{tabular}
\end{ruledtabular}
\end{table}

For continuous $SU(2)$, the fitted mass increases with the bare quark mass, but depends on both the starting conditions and the fit interval (Fig.~\ref{fig:baremass}). The mass shifts relative to $am_0=0.20$ are less sensitive to the initial conditions than the masses themselves. The displayed errors quantify precision within the sampled histories; a stable mass comparison also requires control of sampling and fit-window dependence.

\section{Summary and outlook}\label{sec:summary}

We have constructed finite link sets for $SU(N)$ lattice gauge fields by adding a left coset and the inverses of its elements to a finite subgroup. This fills regions sparsely covered by the subgroup and permits fitting the matrix positions at fixed set size while preserving link reversal. The numerical tests in two-dimensional $U(1)$ and four-dimensional $SU(2)$ determine how far the gains from a small-loop fit extend to other observables.

In two-dimensional $U(1)$, extending $\mathbb Z_6$ to $\mathbb Z_{12}$ accounts for most of the reduction in the small-loop deviations. 
In four-dimensional $SU(2)$, at $\beta=6$, where BI(120) shows signs of freezing, the 336-element set improves both small-loop observables even before fitting. At fixed set size the fit can improve one observable at the expense of the other.
At fixed D336 matrices and weights, ordinary multiplication in both the action and the measurement brings the two small-loop observables much closer to continuous $SU(2)$ at $\beta=6$. The same choice does not consistently improve larger Wilson loops. We have compared the two actions only at this coupling.
On fields generated with the projected action, the D336 charge distribution remains broader than the continuous one after Wilson flow. The pseudoscalar correlators also differ at the same bare parameters. The dependence of the fitted masses on the starting conditions and fit interval limits their interpretation as equilibrium results.
These finite-volume comparisons support using fitted link sets to approximate selected observables at common bare parameters. Agreement in the continuum limit remains open.

The next test is a sequence of enlarged $SU(3)$ link sets in pure gauge theory at matched lattice spacing and physical volume. We plan to compare Wilson loops of fixed physical size and charge distributions at a common physical smoothing radius. For the quark sector, matching renormalized masses and checking local gauge symmetry and reflection positivity will be necessary. These benchmarks can be used to set the accuracy target for digital quantum simulation, where each retained matrix labels a state in a finite link register. At fixed accuracy, one can compare qubit and gate costs and test the preservation of Gauss's law, the local constraint relating gauge flux to color charge.

\begin{acknowledgments}
This work is supported in part by the National Natural Science Foundation of China under grants Nos. 12375080, 12535006 and 12647103, the Ministry of Science and Technology of China under Grant No. 2024YFA1611004, the Guangdong Basic and Applied Basic Research Foundation under Grant No.~2026A1515011306, Shenzhen Science and Technology Innovation Commission under grant No. JCYJ20250604141224032, and by the University Development Fund of the Chinese University of Hong Kong, Shenzhen, under Grant No.~UDF01003869 and No. UDF01002851.

\end{acknowledgments}

\bibliography{ref}

\clearpage
\onecolumngrid
\appendix
\section{Ensemble records and auxiliary checks}
\label{app:records}

This appendix records the run lengths and fitted link sets used in the comparisons. The auxiliary checks examine loop orientation, flow integration and valence-fit stability.

\textit{Ensemble records.} Table~\ref{tab:sampling} gives the production statistics and block sizes. The training couplings for D48, D136 and D336 are $\{2.2,2.4,2.6\}$, $\{3.2,3.4,3.6\}$ and $\{5.8,6.0,6.2\}$, respectively. The separate D48 and D136 validation runs used four chains per coupling, each with 300 thermalization and 300 measurement sweeps. The Wilson-loop comparisons on B and C use the same fitted D336 matrices and weights. For the D12 fit we hold the phases $0$ and $\pi$ fixed and move the other ten phases in inverse pairs, leaving five independent angles. The training couplings are given in Fig.~\ref{fig:u1}.

We use four independent parallel-tempering systems for each $U(1)$ link set, two with hot starts and two with cold starts. Each replica undergoes one local heatbath sweep before an exchange step. We alternate between even and odd pairs of neighboring couplings. Auxiliary replicas improve the overlap between neighboring action distributions. The coupling ladder is fixed after pilot runs.

For a $U(1)$ configuration $\mathcal U$, let $\theta_p$ be the phase of plaquette $p$ and define $E(\mathcal U)=\sum_p[1-\cos\theta_p]$. The probability $P_{\rm swap}$ of exchanging configurations $\mathcal U_i$ and $\mathcal U_j$ at neighboring couplings $\beta_i$ and $\beta_j$ is
\begin{equation}
 P_{\rm swap}=
 \min\left\{1,
 \exp\left[
 (\beta_i-\beta_j)
 \bigl(E(\mathcal U_i)-E(\mathcal U_j)\bigr)
 \right]\right\}.
 \label{eq:u1-pt}
\end{equation}
All replicas within a system use the same link set and integration weights, so the weight factors cancel in the exchange ratio. Measurements are recorded at fixed couplings after the exchange step.

\begin{table}[!ht]
\caption{Sampling and blocking records. Warmup, production and spacing are given in sweeps per chain or per replica. Blocks give the numbers of consecutive measurements used for the gauge, flow and valence analyses, respectively. Retained counts are per coupling and sampled action. For $U(1)$, the counts refer to the measurement couplings in Fig.~\ref{fig:u1}.}
\label{tab:sampling}
\small\setlength{\tabcolsep}{4pt}
\begin{ruledtabular}
\begin{tabular}{llrrrl}
Ensemble family & Count & Warmup & Production & Spacing & Blocks\\ \hline
All $U(1)$ sets on A & $4\times800$ & 2000 & 800 & 1 & 50\\
All $SU(2)$ sets on B & $4\times800$ & 2000 & 4000 & 5 & 20 / 50 / 20\\
All $SU(2)$ sets on C & $4\times1000$ & 2000 & 20\,000 & 20 & 50 / n.a. / n.a.\\
\end{tabular}
\end{ruledtabular}
\end{table}

\textit{Loop and flow checks.} In the linearized Creutz ratio, a loop with ensemble mean $w$ and single-field value $w_{\rm cfg}$ contributes $(w_{\rm cfg}-w)/w$, with the sign in Eq.~\eqref{eq:creutz-observable}. This series is used for $\widehat R$. The large-loop ratios require each ingredient to exceed zero by five standard errors and the logarithm to be defined in every jackknife sample. The B flow calculations use an integration step of 0.025. Step-halving controls use 0.0125 on the first and last retained field of each chain; these checks do not bound every retained field. The individual-field examples in Fig.~\ref{fig:aux} consistently select the final retained field of each chain and interpolate its 41 saved flow values with a shape-preserving interpolant. They illustrate smoothing on fixed fields, rather than the Monte Carlo history or a tunneling rate.

\begin{inlinefigure}
\centering
\includegraphics[width=\textwidth,height=.52\textheight,keepaspectratio]{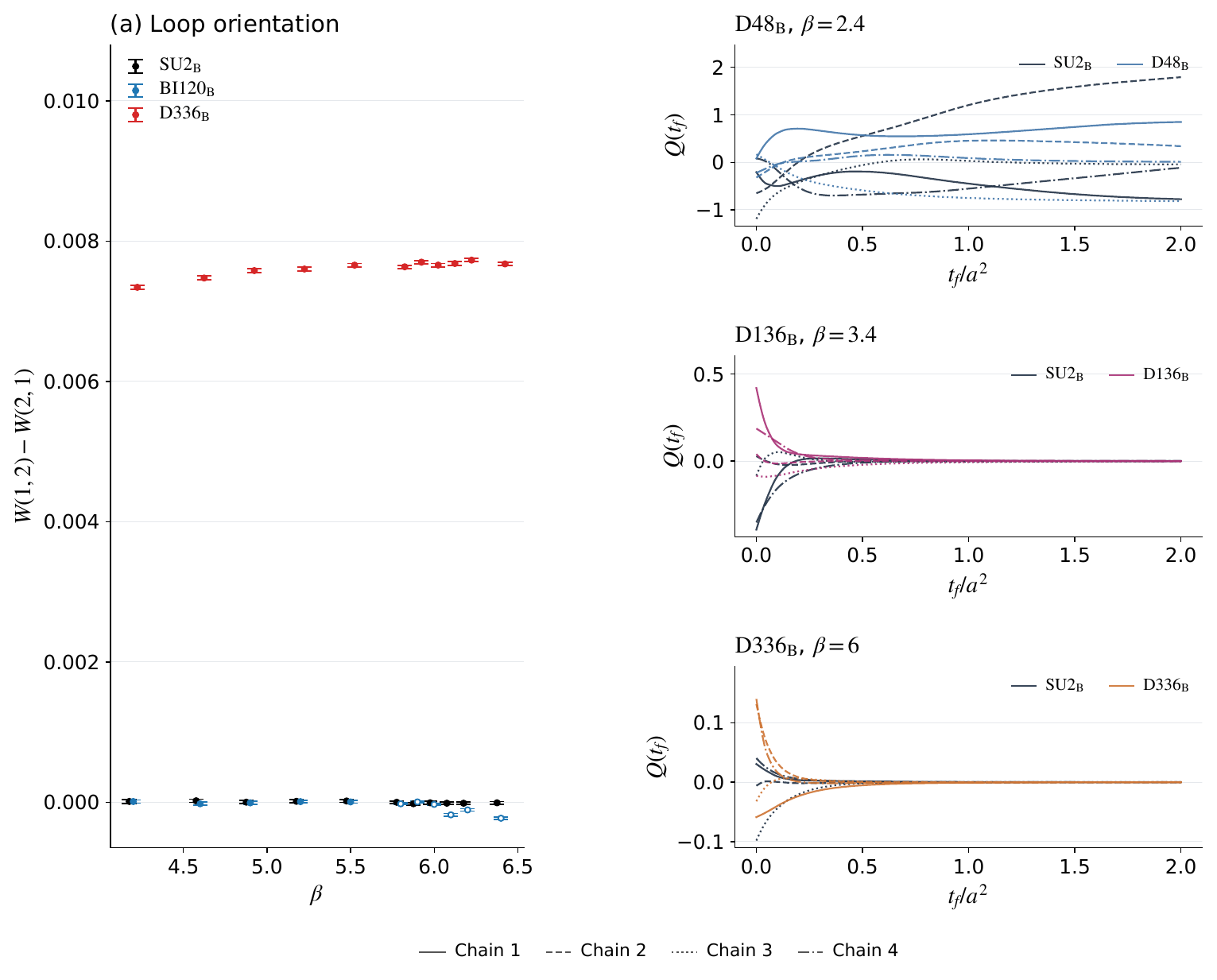}
\caption{Left: orientation difference $\Delta W$ for the ensembles of Fig.~\ref{fig:gauge}. Black, blue and red denote \ens{SU2}{B}, \ens{BI120}{B} and \ens{D336}{B} (P/P), respectively. Bars use 20-measurement blocks. Right: four individual-field Wilson-flow trajectories per ensemble on B, selecting the final retained field of each chain from the samples of Fig.~\ref{fig:flow}. Colors distinguish ensembles and line styles distinguish chains. Curves interpolate 41 saved flow times from $\tau=0$ to 2. The curves follow fixed configurations, not a Monte Carlo history. Horizontal offsets in the left panel separate overlapping points.}
\label{fig:aux}
\end{inlinefigure}

\textit{Valence fits.} The covariance is estimated from the $4\times800$ fields using 20-field blocks, 0.15 diagonal shrinkage and a relative eigenvalue floor of $10^{-9}$. The same full-sample covariance is held fixed in each deleted-block fit. The main window is $t=3,\ldots,8$. Correlator-input sampling checks require $\widehat R\leq1.01$ and an effective sample size of at least 400; the gauge and flow checks use 100. The comparison fit in Fig.~\ref{fig:baremass} uses $t=2,\ldots,7$. The bare-mass shifts use the same deleted blocks at every mass. Conditional fit quality and these sampling checks test different properties.

\end{document}